\documentclass[11pt]{article}
\usepackage[a4paper,margin=2.5cm]{geometry}
\usepackage{amsmath,amssymb,bm}
\usepackage{graphicx}
\usepackage[super,sort&compress,comma]{natbib}
\usepackage{authblk}
\usepackage{setspace}
\usepackage{caption}
\DeclareCaptionLabelSeparator{bar}{ $|$ }
\usepackage[hidelinks]{hyperref}
\graphicspath{{figures/}}

\newcommand{\cmpd}[2]{4-NO$_2$MBA$_2$#1#2$_4\cdot$H$_2$O}
\newcommand{\up}{\uparrow}
\newcommand{\dn}{\downarrow}
\newcommand{\Lv}{\mathbf L}

\begin{document}
\title{Chiral polar $d$-wave altermagnets with magnetochiral spin splitting in two-dimensional hybrid metal halides}
\author[1,*]{Palanichamy Gayathri}
\author[1]{Biplab Sanyal}
\author[1,*]{Jonas Fransson}
\affil[1]{Department of Physics and Astronomy, Uppsala University, Box-516, 75237 Uppsala, Sweden}
\affil[*]{gayathri.palanichamy@physics.uu.se; jonas.fransson@physics.uu.se}
\date{}
\maketitle
\begin{abstract}
Altermagnets are collinear magnets with compensated moments whose electronic bands are nevertheless spin split in
momentum space without spin-orbit coupling (SOC). Using first-principles calculations, we predict a family of
two-dimensional hybrid metal halides, S-\cmpd{M}{X} (M = Mn, Fe, Co, Ni, Cu; X = Br, Cl), derived from the chiral polar
layered perovskite S-\cmpd{Pb}{Br} (space group $P2_1$), that are altermagnetic, chiral and polar at the same time. The
two metal ions of each layer are related only by the $2_1$ screw axis, which makes the in-layer N\'eel order a $d$-wave
altermagnet. Among seven collinear orders, it is the ground state for Mn, Fe, Co and Ni in both bromides and chlorides,
with negligible interlayer coupling, whereas the Cu compounds are ferromagnetic. The spin splitting is of exchange origin
and reaches 62\,meV in the Mn bromide. SOC adds a nonreciprocal band shift whose direction is set by the N\'eel vector
of each metal. The handedness of the crystal controls the splitting: the two enantiomers have opposite altermagnetic
splitting at every in-plane wave vector and, with SOC, opposite in-plane spin textures on identical bands or, for a N\'eel vector
normal to the layer, opposite nonreciprocal band shifts, a magnetochiral effect. Chiral hybrid metal halides are thus
altermagnets whose spin splitting can be selected by the choice of enantiomer.
\end{abstract}

\onehalfspacing

\section*{Introduction}
Altermagnets form a third class of collinear magnets besides ferromagnets and conventional
antiferromagnets\cite{smejkal2022prx,smejkal2022landscape,mazin2022,hayami2019,yuan2020}. Like antiferromagnets, they
have compensated moments and no net magnetization; like ferromagnets, they have spin-split electronic bands. Their
opposite-spin sublattices are related by a rotation or a mirror rather than by a translation or inversion, so that the
bands are spin split in momentum space even without spin-orbit coupling (SOC). The splitting has an even-parity $d$-,
$g$- or $i$-wave form dictated by the spin-group symmetry\cite{brinkman1966,litvin1974,smejkal2022prx} and has been
observed by angle-resolved photoemission in MnTe and CrSb\cite{krempasky2024,reimers2024}. Since it originates from the
exchange interaction, it can reach hundreds of meV and generate spin-polarized currents in compensated
magnets\cite{gonzalez2021,ahn2019}, which makes altermagnets attractive for spintronics.

Most altermagnets identified so far are centrosymmetric inorganic crystals. Recent work has extended the concept to
lower symmetries and to molecular materials. Polar altermagnets have been proposed in which ferroelectric or
antiferroelectric switching controls the spin splitting\cite{gu2025,duan2025}, layered perovskites and
Ruddlesden-Popper phases have been identified as natural hosts\cite{bernardini2025}, and altermagnetic two-dimensional
metal-organic frameworks have been predicted\cite{che2024}.

Two-dimensional hybrid organic-inorganic perovskites add chirality to these ingredients. Chiral organic cations
crystallize these materials in Sohncke space groups\cite{fecher2022,long2020,jana2020}, and in the frequent group
$P2_1$ the polar $2_1$ axis lies in the inorganic layer. In the lead halides this produces an in-plane
polarization\cite{afm2026} and a persistent spin texture of the conduction band\cite{kp2026}. The same layered
framework is a classic host of two-dimensional magnetism: manganese(II) halide perovskites are antiferromagnets and
copper(II) halide perovskites ferromagnets\cite{dejongh1974}, and chiral magnetic hybrid perovskites with coupled polar
and magnetic order have been realized\cite{zheng2024}. Chiral hybrid metal halides therefore combine handedness, a
polar axis and magnetic layers in one crystal.

However, altermagnetism in chiral hybrid metal halides has not yet been examined systematically across a family of
compounds. It remains to be established whether the in-layer antiferromagnetic order is altermagnetic for all $3d$
metals and halides and is the magnetic ground state, which states carry the spin splitting and what determines its size,
whether the splitting originates from exchange or from SOC, and how SOC and the handedness of the crystal modify the
bands.

In this paper, we study the two-dimensional family S-\cmpd{M}{X} (M = Mn, Fe, Co, Ni, Cu; X = Br, Cl), derived from the
chiral polar lead bromide S-\cmpd{Pb}{Br} as the parent compound, by density-functional theory. We show that the two
metal sites of each layer are related only by the $2_1$ screw axis, so that every antiferromagnetic member is a $d$-wave
altermagnet, and we find that the in-layer N\'eel state is the lowest of seven collinear orders for M = Mn, Fe, Co and
Ni, with negligible interlayer coupling, whereas the Cu compounds are ferromagnetic. Without SOC, the top valence band of
MnBr$_4$ splits by up to 62\,meV, twice as much as in the chloride. This band is 75\% Br $4p$ and 24\% Mn $3d$, whereas
the organic $\pi^*$ conduction band remains spin degenerate. A comparison with nonmagnetic calculations including SOC
shows that the splitting is of exchange origin: SOC alone splits the Mn $3d$ states by only 5\,meV and the Br $4p$
states by up to 74\,meV with a different momentum dependence, while the Pb $6p$ conduction band of the parent splits by
0.57\,eV. With SOC, the N\'eel vector lies along the polar axis for Mn and perpendicular to it for Fe, Co and Ni, the
bands become nonreciprocal by up to 36\,meV along a direction set by the N\'eel vector, and the $d$-wave spin texture
survives in the Mn and Fe compounds. Finally, the two enantiomers have opposite polarizations along the polar axis and opposite altermagnetic
splitting at every in-plane wave vector; with SOC, they have opposite in-plane spin textures or, for a N\'eel vector normal to the layer, opposite
nonreciprocal band shifts, a magnetochiral effect. Since the sign of the spin splitting is set by the handedness of
the organic cation, it can be chosen during synthesis, which makes chiral hybrid metal halides promising materials for
spintronics without a net magnetization.

\section*{Results}
\subsection*{Structure and symmetry}
\begin{figure}[t]
\includegraphics[width=\textwidth]{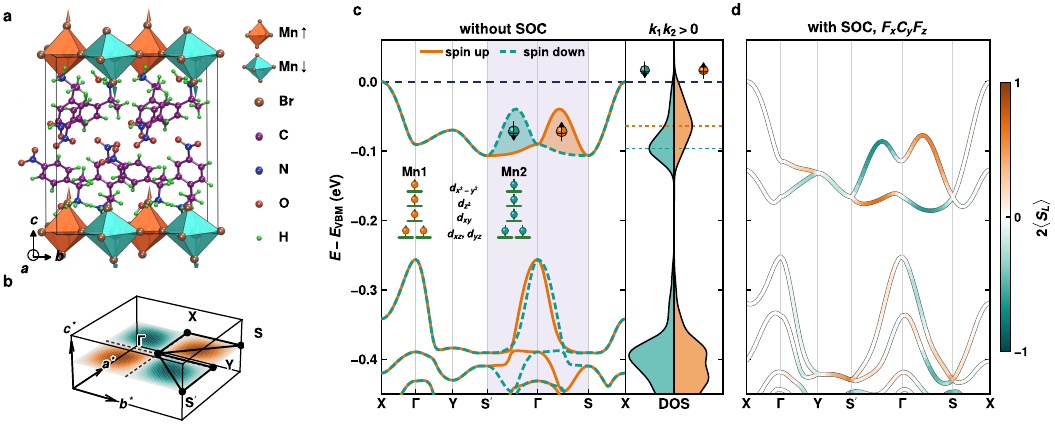}
\caption{\label{fig:structure}\textbf{S-\cmpd{Mn}{Br}, the representative compound.} (a) Side view along $a$, two cells
along $b$. The $2_1$ screw axis along $b$ relates the octahedra of the two spin sublattices, which include the distant
sixth Br at 4.0\,\AA; arrows: moments, drawn along the layer normal. (b) Brillouin zone with the band path of (c, d). The
$k_z=0$ plane is colored by the sign of $\Delta E=E_\up-E_\dn$ of the top valence band (VB1; orange: $\Delta E>0$);
dashed: nodal lines. (c) N\'eel state without SOC. Left: bands relative to the valence-band maximum (VBM); shaded:
S$'$--$\Gamma$--S; filled: splitting of VB1, with the spin of the higher band. Inset: Mn $3d$ levels in the
square-pyramidal ($C_{4v}$) field (high-spin $d^5$, not to scale). Right: density of states (DOS) for $k_1k_2>0$;
horizontal lines mark the VB1 peaks. For $k_1k_2<0$ the two spins are exchanged. (d) Bands with SOC and $\Lv$ along the
easy axis $b$, colored by the spin component along $\Lv$, $2\langle S_L\rangle$.}
\end{figure}

We use MnBr$_4$, the compound with the strongest exchange and the largest splitting, as the representative example
(Fig.~\ref{fig:structure}) and compare the other compounds in Figs.~\ref{fig:maps} and \ref{fig:elements},
Table~\ref{tab:sys} and Supplementary Figs.~2 and 3. The cell contains one inorganic layer with two M sites [Fig.~\ref{fig:structure}(a)], related by
the $2_1$ screw axis along $b$, the polar axis of the crystal. Replacing Pb by a $3d$ ion changes the coordination. Pb has six Br neighbors at
2.95--3.19\,\AA{} and forms corner-sharing octahedra. After relaxation, Mn has five halide neighbors (2.61--2.84\,\AA{} in
the bromide, the sixth at 4.0\,\AA) and forms chains of corner-sharing square pyramids, whereas Fe, Co and Ni have four
(2.3--2.5\,\AA) in flattened tetrahedra and Cu four in a square-planar arrangement, with the remaining two halides at
3.5--4.0\,\AA{} and no halide shared between metal sites. The small $3d$ ions thus do not keep the octahedral layer of the
parent, and the compounds are layered hybrid metal halides rather than perovskites in the strict sense. The symmetry
relation between the two metal sites is unchanged: each M has its nearest metal neighbors on the other site, connected
through shared halides (Mn) or through M--X$\cdots$X--M contacts (Fe--Cu), and the N\'eel state of the cell is the
checkerboard antiferromagnet of the layer.

In the N\'eel state the opposite-spin sublattices are connected by the screw combined with a spin flip, and neither by
inversion, which a chiral crystal lacks, nor by a lattice translation. This is the defining condition of an
altermagnet\cite{smejkal2022prx}. Without SOC, spin and space transform independently, and the relevant spin-group
operations are
\begin{align}
[C_2\|2_1]:&\quad E_\up(\mathbf k)=E_\dn(R\mathbf k),\label{eq:screw}\\
[\bar C_2\|\mathcal T]:&\quad E_s(\mathbf k)=E_s(-\mathbf k),\label{eq:spinonly}
\end{align}
where $R:(k_1,k_2,k_3)\to(-k_1,k_2,-k_3)$ is the point operation of the screw and Eq.~(\ref{eq:spinonly}) holds in any
collinear magnet. In the plane $k_3=0$ the spin splitting $\Delta E=E_\up-E_\dn$ therefore obeys
\begin{equation}
\Delta E(k_1,k_2)=-\Delta E(-k_1,k_2)=-\Delta E(k_1,-k_2).
\label{eq:dwave}
\end{equation}
It is odd in $k_1$ and in $k_2$, $\Delta E\propto k_1k_2$ to lowest order, which is a $d_{xy}$-wave form. It vanishes on
$\Gamma$--X and $\Gamma$--Y and on the zone boundary $k_{1,2}=\frac12$, where $-\frac12\equiv\frac12$, and it has opposite signs on
the two diagonals $\Gamma$--S and $\Gamma$--S$'$ [Fig.~\ref{fig:structure}(b)]. These statements follow from the
symmetry of the cell alone and hold for every metal and halide.

\begin{figure}[t]
\includegraphics[width=\textwidth]{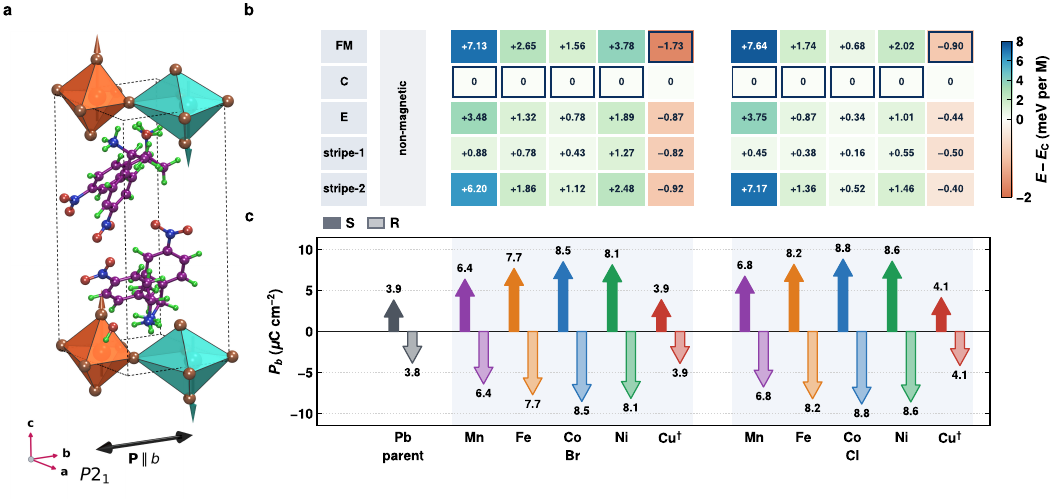}
\caption{\label{fig:pol}\textbf{Magnetic order and polarization of the family.} (a) One cell of S-\cmpd{Mn}{Br}, colored
as in Fig.~\ref{fig:structure}(a); double arrow: polar $2_1$ axis $b$. (b) Energies of the collinear orders
(Supplementary Fig.~1 and Supplementary Table~1) relative to the in-layer N\'eel (C) order; framed: lowest order. A and
G, within 0.01\,meV per M of FM and C, are omitted. (c) Berry-phase polarization $P_b$ of the S and R enantiomers in the
N\'eel state, for the Pb parent\cite{afm2026} and the ten compounds; labels: $|P_b|$. R is the mirror image $m_y$ of S,
in the same axes. $^\dagger$Cu: N\'eel state for comparison; the ground state is ferromagnetic.}
\end{figure}

The $2_1$ axis $b$ is also the polar axis, so every compound carries a spontaneous polarization along $b$, as the Pb
parent does\cite{afm2026}. Berry-phase calculations\cite{kingsmith1993,resta1994} in the N\'eel state, with $P_b$
followed continuously from a non-polar reference, give $P_b$ between 6.4 and 8.8\,$\mu$C\,cm$^{-2}$ for M = Mn--Ni and
3.9 and 4.1\,$\mu$C\,cm$^{-2}$ for Cu, along the same direction as in the parent (3.85\,$\mu$C\,cm$^{-2}$) for every S
compound [Fig.~\ref{fig:pol}(c)]. The $3d$ ions therefore keep, and for M = Mn--Ni enhance, the polarization of the
parent. The mirror image $m_y$, which reverses $b$, turns S into R at the same energy and gives
$P_R=-P_S$ to within $10^{-3}$\,$\mu$C\,cm$^{-2}$: with the layers in the same orientation, the two enantiomers have
opposite polarizations. Because $m_y$ also reverses the altermagnetic splitting at every wave vector (see the section on
the enantiomers), the enantiomers combine opposite polarization with opposite spin splitting.

\subsection*{Magnetic order}
\begin{table}[t]
\caption{\label{tab:sys}\textbf{Magnetic compounds S-\cmpd{M}{X}.} Hubbard $U$ (eV), moment of M in the N\'eel state $|m|$
($\mu_B$), energy of the N\'eel state relative to the ferromagnet (meV per M), lower-energy state of the two, band gap of the N\'eel
state (eV), largest spin splitting on a $13\times13$ grid of the in-plane zone (meV) of the top valence band (VB1), the next band (VB2) and
the lowest conduction band (CB), largest splitting on the axes $k_1=0$ and $k_2=0$ (meV), which vanishes by symmetry, and
the weight (\%) of M $3d$ and X $p$ states in the top valence band at the diagonal point closest to
$(\frac14,\frac14)$.}
\centering\footnotesize\setlength{\tabcolsep}{4pt}
\begin{tabular}{llccccccccccc}
\hline\hline
M & X & $U$ & $|m|$ & $E_\mathrm{AFM}-E_\mathrm{FM}$ & lower state & gap & VB1 & VB2 & CB & axes & M $3d$ & X $p$\\
\hline
Mn & Br & 3.9 & 4.60 & $-$7.1 & AFM & 1.88 & 61.6 & 33.2 & 0.17 & 0.01 & 24 & 75\\
Fe & Br & 5.3 & 3.69 & $-$2.7 & AFM & 1.93 & 15.0 & 5.1 & 0.05 & 0.01 & 45 & 53\\
Co & Br & 3.32 & 2.61 & $-$1.6 & AFM & 1.95 & 3.8 & 26.4 & 0.16 & 0.33 & 20 & 78\\
Ni & Br & 6.2 & 1.72 & $-$3.8 & AFM & 2.08 & 13.9 & 32.9 & 0.07 & 0.00 & 2 & 96\\
Cu & Br & 4.0 & 0.49 & $+$1.7 & FM & 1.15 & 20.9 & 13.3 & 13.63 & 0.01 & 23 & 76\\
\hline
Mn & Cl & 3.9 & 4.60 & $-$7.6 & AFM & 2.20 & 31.2 & 26.2 & 0.12 & 0.00 & 35 & 64\\
Fe & Cl & 5.3 & 3.70 & $-$1.7 & AFM & 2.10 & 2.5 & 4.1 & 0.04 & 0.06 & 70 & 28\\
Co & Cl & 3.32 & 2.64 & $-$0.7 & AFM & 2.26 & 1.5 & 1.5 & 0.16 & 0.09 & 58 & 40\\
Ni & Cl & 6.2 & 1.75 & $-$2.0 & AFM & 2.59 & 2.1 & 8.2 & 0.02 & 0.00 & 7 & 87\\
Cu & Cl & 4.0 & 0.58 & $+$0.9 & FM & 1.57 & 13.6 & 4.8 & 7.41 & 0.01 & 26 & 73\\
\hline\hline
\end{tabular}

\end{table}

The exchange energies are small, a few meV per M (Table~\ref{tab:sys}), as expected for superexchange through single
halide bridges (Mn) or through two halides in contact (Fe--Cu). The N\'eel state is lower in energy than the ferromagnet for
Mn, Fe, Co and Ni in both halides [Table~\ref{tab:sys}; Fig.~\ref{fig:pol}(b); Supplementary Fig.~2(a)]. Mn has the strongest coupling, $E_\mathrm{AFM}-E_\mathrm{FM}=-7.1$ (Br) and
$-7.6$\,meV (Cl) per Mn, in line with the antiferromagnetism of the layered manganese(II) halides\cite{dejongh1974}.
For FeCl$_4$, with both states in the same $d^6$ orbital occupation, $E_\mathrm{AFM}-E_\mathrm{FM}=-1.7$\,meV per Fe. The moments correspond to high-spin $d^5$--$d^8$ ions.

Cu is ferromagnetic in both halides ($+1.7$ and $+0.9$\,meV per Cu). The Jahn-Teller-active $d^9$ ion is square planar,
and its exchange is ferromagnetic, as in the layered copper halides, which are two-dimensional
ferromagnets\cite{dejongh1974}. The Cu compounds are therefore not altermagnets in their lower-energy state; their N\'eel-state
bands are included for comparison.

The unit cell holds one layer with two metal sites, so the N\'eel order is the only antiferromagnetic order it can
contain. To test whether it is the ground state, we compared it with the collinear orders that fit in cells doubled
along $a$, $b$ or $c$: the FM, A, C and G orders of Wollan and Koehler\cite{wollan1955} and, because the layer is not
cubic, the in-plane stripe and E-type orders that compete with the N\'eel order on square-like
nets\cite{chandra1988,munoz2001} [Fig.~\ref{fig:pol}(b) and Supplementary Table~1; the orders are drawn in Supplementary Fig.~1]. Within a layer the nearest metal pairs form zigzag
chains along $b$ (5.36\,\AA{} in MnBr$_4$), and neighboring chains are 6.5\,\AA{} apart. In the N\'eel order both the
pairs within a chain and the nearest pairs of neighboring chains are antiparallel. Stripe-1 makes the interchain pairs
parallel, stripe-2 the intrachain pairs, and the E-type order (E in Fig.~\ref{fig:pol}(b)) doubles the period along the chains
($\uparrow\uparrow\downarrow\downarrow$). The N\'eel order is the lowest of
the in-plane orders for Mn, Fe, Co and Ni in both halides. Its closest competitor is always stripe-1, 0.16--1.27\,meV per
M higher, and the energies are additive to within 0.05\,meV per M, $E_\mathrm{FM}=E_\mathrm{stripe\text{-}1}+
E_\mathrm{stripe\text{-}2}$, so that two antiferromagnetic couplings describe the layer: a dominant one along the chains
and a weaker one between them (0.88 against 6.20\,meV per Mn in MnBr$_4$). In CuBr$_4$ and CuCl$_4$ the ferromagnet is the
lowest order.

Along $c$ the inorganic layers are separated by the organic bilayer ($c=17.6$\,\AA). The C and G orders differ by less than
0.01\,meV per M, within the numerical accuracy (C: N\'eel layers stacked ferromagnetically; G: antiferromagnetically),
and the A order (ferromagnetic layers stacked antiferromagnetically) lies within 0.01\,meV per M of the ferromagnet
(0.09\,meV in FeCl$_4$): the interlayer coupling is
negligible, and each layer orders on its own. This matters for the altermagnetism of the bulk crystal. In the C order the
spin sublattices of the crystal are those of one layer, related by the screw, and the crystal is an altermagnet. In the
G order up and down sites of neighboring layers are related by the translation $c$, which makes the bulk bands spin
degenerate; each layer keeps its splitting, but neighboring layers carry opposite splittings, a layer-locked form of
altermagnetism. A single layer is altermagnetic in both cases. The weak ferromagnetic moment of the section on spin-orbit coupling
offers a way to select the stacking: it follows the N\'eel vector of each layer and therefore adds up in the C order and
cancels in the G order, so that a magnetic field favors the altermagnetic C stacking, by about 8\,$\mu$eV per Mn and tesla
in MnBr$_4$.

\subsection*{Altermagnetic spin splitting without SOC}
\begin{figure}[t]
\includegraphics[width=\textwidth]{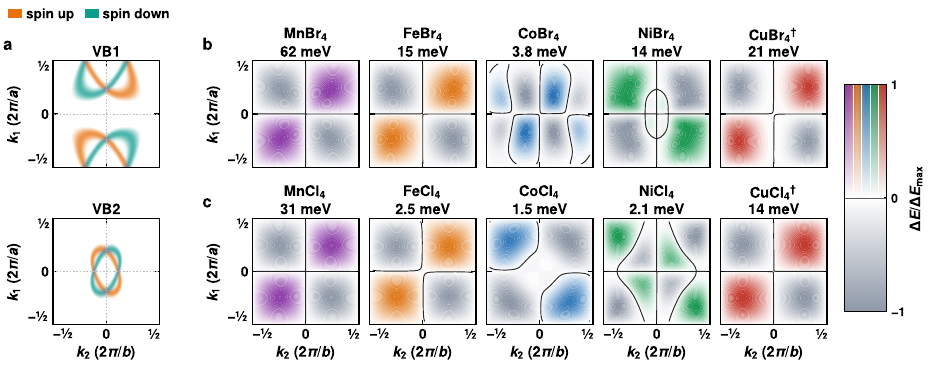}
\caption{\label{fig:maps}\textbf{$d$-wave spin splitting in momentum space.} (a) Constant-energy maps of MnBr$_4$, colored
by the spin polarization (gray: unpolarized): the top valence band (VB1) at $E-E_\mathrm{VBM}=-40$\,meV and the second
valence band (VB2) at $-291$\,meV, 35\,meV below its maximum at $\Gamma$. (b, c) Spin splitting $\Delta E=E_\up-E_\dn$
of VB1 for (b) the bromides and (c) the chlorides, normalized to the maximum given above each map. Positive values have
the color of the metal (color bar, left to right: Mn, Fe, Co, Ni, Cu), negative values are gray; black lines:
$\Delta E=0$ inside the zone. $^\dagger$The ferromagnetic state is lower in energy than the N\'eel state.}
\end{figure}

In every antiferromagnetic compound the bands are spin degenerate along X--$\Gamma$--Y and split along the diagonals,
with up and down exchanged between $\Gamma$--S$'$ and $\Gamma$--S [Fig.~\ref{fig:structure}(c); all compounds in Supplementary Fig.~3].
Over the whole zone the splitting is odd in $k_1$ and in $k_2$ and vanishes on both axes and on the zone boundary
[Fig.~\ref{fig:maps}(b,c)]; the largest value on the axes is 0.33\,meV (CoBr$_4$, VB2), 1\% of the splitting of that band (Table~\ref{tab:sys}), at the level of the numerical
accuracy. All antiferromagnetic compounds are therefore $d$-wave altermagnets, as required by Eq.~(\ref{eq:dwave}). Because $[C_2\|2_1]$ maps the spin-up bands at $\mathbf k$ onto the
spin-down bands at $R\mathbf k$ [Eq.~(\ref{eq:screw})], the total DOS is the same for both spins (Supplementary Fig.~12), as
in any altermagnet; the splitting appears in the DOS of one half of the zone, $k_1k_2>0$, where the spin-up and
spin-down peaks of VB1 are 32\,meV apart [Fig.~\ref{fig:structure}(c), right]. The
same symmetry appears as a rotation of the constant-energy contours: the spin-up and spin-down contours of the second
valence band of MnBr$_4$ are ellipses elongated along the two opposite diagonals [Fig.~\ref{fig:maps}(a), lower map], the momentum-space
analog of the two sublattices rotated into each other by the screw.

The size of the splitting varies strongly through the series [Fig.~\ref{fig:maps}(b,c), Table~\ref{tab:sys}]. It is largest in MnBr$_4$,
62\,meV in the top valence band and 33\,meV in the next one. In MnBr$_4$ the maximum lies 40\,meV below the VBM, which is
at X and spin degenerate, so a hole doping of a few tens of meV would populate spin-split states. A band with weight on
both sublattices experiences the spin-up and spin-down exchange fields with $\mathbf k$-dependent weights, because the
coordination units on the two sites are oriented differently. The splitting therefore grows with the exchange field,
which is largest for high-spin Mn$^{2+}$, and with the M $3d$ admixture of the band. It does not simply follow the
moment: in CoBr$_4$ the top band splits by only 4\,meV and the next one by 26\,meV, and the map of the top band has
additional nodal lines [Fig.~\ref{fig:maps}(b)] because two bands with opposite splittings cross near the VBM. The
symmetry is unchanged; only the $\mathbf k$-dependence within each quadrant is richer. For every metal the bromide
splits more than the chloride, by a factor of 2 for Mn (62 against 31\,meV) and by more for Fe, Co and Ni.

\subsection*{Element character of the split bands}
\begin{figure}[t]
\includegraphics[width=\textwidth]{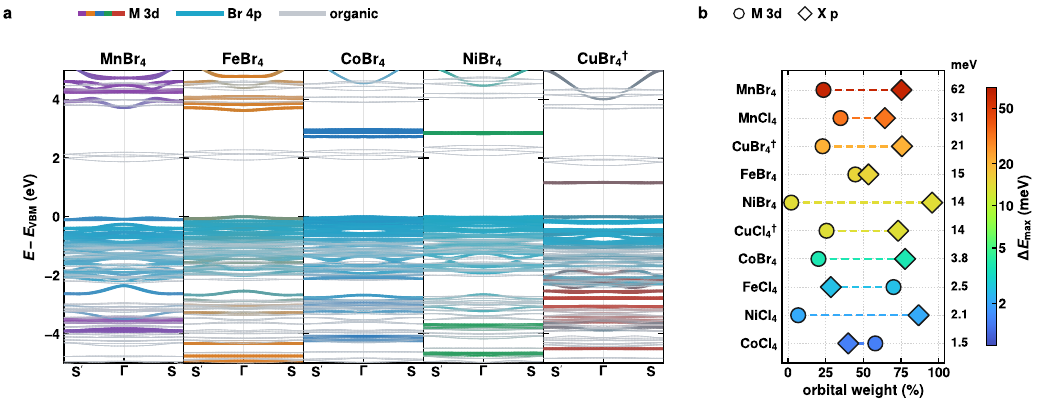}
\caption{\label{fig:elements}\textbf{Element character of the bands (N\'eel state, no SOC).} (a) Bands of the five
bromides along S$'$--$\Gamma$--S (solid: spin up; dashed: spin down). The color mixes the M $3d$, Br $4p$ and organic
weights, and the line width grows with the M $3d$ + Br $4p$ weight. (b) M $3d$ and X $p$ weights of the top valence band
at the diagonal point closest to $(\frac14,\frac14)$. The compounds are ordered by the largest splitting of this band,
$\Delta E_\mathrm{max}$ (Table~\ref{tab:sys}). $^\dagger$Cu: ferromagnetic ground state.}
\end{figure}

The element projections identify which states carry the splitting [Fig.~\ref{fig:elements}]. In MnBr$_4$ the filled
majority Mn $3d$ states lie 3.5--4\,eV below the VBM and the empty minority states 4\,eV above it, as expected for
high-spin $d^5$ with a large exchange splitting. The upper valence bands, from the VBM to about $-2$\,eV, are Br $4p$
states with an admixture of Mn $3d$, and the lowest conduction bands, 1.9\,eV above the VBM, are $\pi^*$ states of the
nitrophenyl groups with no metal weight [Fig.~\ref{fig:elements}(a)]. The top valence band, which carries the 62\,meV
splitting, is 75\% Br $4p$ and 24\% Mn $3d$ at the point of largest splitting [Figs.~\ref{fig:structure}(c) and \ref{fig:elements}(b)]. The splitting
is thus a property of the Br $4p$ band, transmitted from the Mn moments through Mn--Br hybridization: the halide states
themselves have no moment, but they inherit the sublattice-dependent exchange field through their Mn $3d$ admixture.

The five bromides follow the same pattern [Fig.~\ref{fig:elements}(a)]: the top valence bands are Br $4p$ bands with an
M $3d$ admixture, the occupied M $3d$ bands lie 2.5--6\,eV below the VBM, and the empty minority $3d$ bands lie
2.7--4.9\,eV above it in Mn, Fe, Co and Ni; in Cu the empty $d_{x^2-y^2}$ band lies only 1.2\,eV above the VBM, below the
molecular $\pi^*$ bands. Across the series the metal admixture of the top valence band [Table~\ref{tab:sys}, Fig.~\ref{fig:elements}(b)] varies
from a few percent in NiCl$_4$ to more than half in FeCl$_4$ and CoCl$_4$. A large admixture alone does not give a large
splitting: in FeCl$_4$ the top band is mainly Fe $3d$ but nearly dispersionless and splits by only 2.5\,meV, because the
splitting requires a band that extends over both sublattices with $\mathbf k$-dependent weights. The largest splittings
occur where a dispersive halide band has a moderate admixture of a strongly spin-polarized $d$ shell, as in MnBr$_4$. The
Br $4p$ states lie closer in energy to the M $3d$ states and are more extended than Cl $3p$, which explains the larger
splitting of the bromides. The molecular conduction bands stay degenerate (below 0.2\,meV) in all compounds except Cu,
where the conduction band is the empty $d_{x^2-y^2}$ hole band and splits by 14\,meV (Br). A spin-split conduction band
would therefore require a metal with empty $d$ states at the band edge, or a cation whose acceptor states lie above the
metal $d$ states.

\subsection*{Exchange splitting and spin-orbit splitting}
To separate the exchange splitting from the splitting that SOC alone would produce, we compare the N\'eel state without
SOC with the non-magnetic compounds with SOC [Supplementary Fig.~11]. Without magnetism, the crystal has time-reversal
symmetry and every band is a Kramers pair split only by SOC. In the Mn compound the pair at the Fermi level, which is
91\% Mn $3d$, splits by at most 5\,meV, reflecting the weak SOC of the $3d$ shell. The Br $4p$ pairs split more, up to
74\,meV for a pair 1.76\,eV below the Fermi level (79\% Br $4p$), with the largest values near $\Gamma$ on X--$\Gamma$. In
the Pb parent the Pb $6p$ conduction pair splits by up to 0.57\,eV on X--$\Gamma$, and the top valence pair (78\% Br $4p$,
22\% Pb $6s$) by 0.11\,eV, with the persistent texture of the lead compound\cite{kp2026}.

The comparison shows that the 62\,meV splitting of the top valence band of MnBr$_4$ is of exchange origin. SOC alone
splits the Mn $3d$ states by an order of magnitude less. It splits the Br $4p$ bands by a similar amount, but with a
different momentum dependence: the SOC splitting of a Kramers pair is largest on X--$\Gamma$ and nonzero on
$\Gamma$--Y, where the exchange splitting vanishes by symmetry, and it does not change sign between the two diagonals.
SOC is weak on Mn and moderate on Br, so in the magnetic compounds it acts as a perturbation of the altermagnetic bands,
as discussed next, while the large SOC of the parent disappears together with Pb.

\subsection*{Altermagnetism with spin-orbit coupling}
\begin{table}[b]
\caption{\label{tab:soc}\textbf{SOC in the antiferromagnetic bromides.} Energy of the N\'eel vector $\Lv$ along $a$, $b$, $c$
relative to the easy axis ($\mu$eV per M), the resulting ground state in Bertaut's notation (C $=\mathbf m_1-\mathbf m_2$,
F $=\mathbf m_1+\mathbf m_2$), and the largest asymmetry $|E(\mathbf k)-E(-\mathbf k)|$ of the top two valence
bands (meV) along $a^*$, the diagonal and $b^*$ for $\Lv$ on the easy axis.}
\centering\footnotesize\setlength{\tabcolsep}{4pt}
\begin{tabular}{lccccccc}
\hline\hline
M & $a$ & $b$ & $c$ & order & $a^*$ & diag. & $b^*$\\
\hline
Mn & 15 & 0 & 88 & $F_xC_yF_z$ & 14.4 & 15.9 & 0.1\\
Fe & 0 & 898 & 661 & $C_xF_yC_z$ & 0.0 & 17.0 & 14.1\\
Co & 0 & 526 & 17 & $C_xF_yC_z$ & 0.0 & 9.7 & 35.7\\
Ni & 380 & 321 & 0 & $C_xF_yC_z$ & 0.0 & 22.7 & 34.1\\
\hline\hline
\end{tabular}

\end{table}

With SOC the spin is coupled to the lattice, and the band symmetries depend on the direction of the N\'eel vector $\Lv$.
Mn$^{2+}$ ($d^5$, no orbital moment) has an anisotropy of only tens of $\mu$eV per Mn, with $\Lv\parallel b$, the polar
axis, preferred (Table~\ref{tab:soc}; Supplementary Fig.~6). Fe, Co and Ni have anisotropies of 0.3--0.9\,meV per M from
their orbital moments and prefer $\Lv\parallel a$ (Fe, Co) or $\Lv\parallel c$ (Ni).
In Bertaut's notation\cite{bertaut1968}, with C $=\mathbf m_1-\mathbf m_2$ and F $=\mathbf m_1+\mathbf m_2$ for the two
metal sites, the ground states are $F_xC_yF_z$ for Mn and $C_xF_yC_z$ for Fe, Co and Ni. The large C component lies
along $y$ for Mn, along $x$ for Fe and Co, and along $z$ for Ni; the other components are small, and the F components are
the weak ferromagnetic canting discussed below.

The magnetic symmetry now depends on $\Lv$. A twofold rotation about $b$ reverses the moment components perpendicular to
$b$. For $\Lv\perp b$ the screw $2_1$ alone maps the N\'eel structure onto itself, the magnetic space group is $P2_1$, and
\begin{equation}
E(k_1,k_2)=E(-k_1,k_2)\qquad(\Lv\perp b).
\label{eq:Lperp}
\end{equation}
For $\Lv\parallel b$ only the screw combined with time reversal is a symmetry, the group is $P2_1'$, and
\begin{equation}
E(k_1,k_2)=E(k_1,-k_2)\qquad(\Lv\parallel b).
\label{eq:Lpar}
\end{equation}
Neither group contains inversion or pure time reversal, so $E(\mathbf k)\neq E(-\mathbf k)$ is allowed in general, and the
two equations fix the direction along which the bands remain reciprocal: $a^*$ for $\Lv\perp b$ and $b^*$ for
$\Lv\parallel b$.

\begin{figure}[t]
\includegraphics[width=\textwidth]{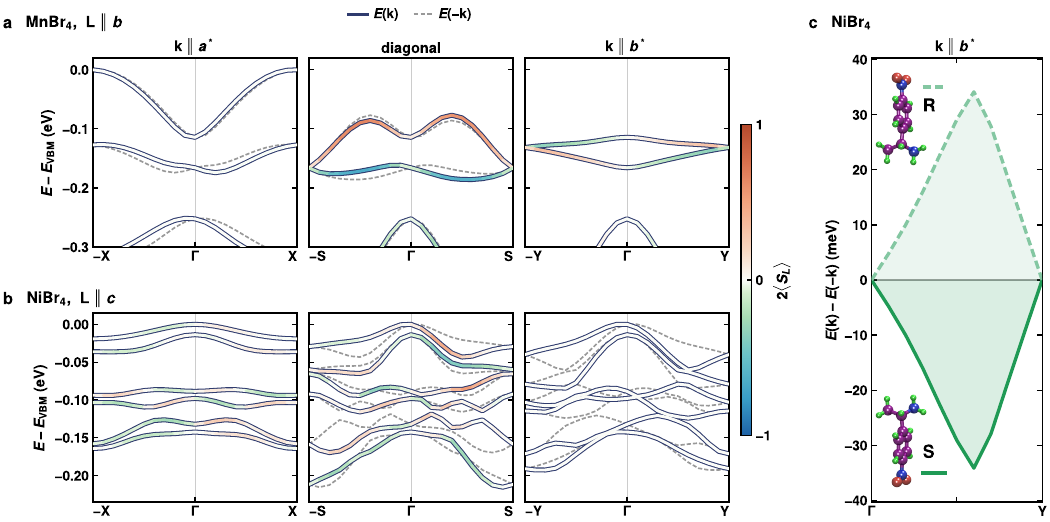}
\caption{\label{fig:pm}\textbf{Nonreciprocal bands and their reversal by handedness.} (a, b) Bands with SOC on lines
through $\Gamma$ for (a) MnBr$_4$ and (b) NiBr$_4$: $E(\mathbf k)$, colored by the spin component along $\Lv$,
$2\langle S_L\rangle$, and $E(-\mathbf k)$ (dashed). Where the two coincide, the bands are reciprocal. (c) Asymmetry
$E(\mathbf k)-E(-\mathbf k)$ of the top valence band of NiBr$_4$ along $b^*$ for the S (solid) and R (dashed)
enantiomers; insets: the S cation and its mirror image, the R cation.}
\end{figure}

The calculations follow these rules [Table~\ref{tab:soc}, Fig.~\ref{fig:pm}(a, b)]. In Fe, Co and Ni
($\Lv\perp b$) the bands are reciprocal along $a^*$ to within 0.04\,meV and asymmetric along $b^*$ by 14--36\,meV. In Mn
($\Lv\parallel b$) the asymmetry moves to $a^*$ (14\,meV), and the bands are reciprocal along $b^*$ (0.1\,meV). Along the
diagonal the bands are asymmetric in all compounds, by 10--23\,meV. In each case the spin component along $\Lv$ keeps the
$d$-wave sign change between the two diagonals [Figs.~\ref{fig:structure}(d) and \ref{fig:pm}]. SOC also lifts the
degeneracies on the axes: in MnBr$_4$ the top valence pair at X splits by 127\,meV and at $\Gamma$ by 52\,meV, whereas at Y
and on the zone-boundary line Y--S$'$ ($k_2=\frac12$) the pairs stay degenerate to 0.1\,meV: there the screw combined with
time reversal squares to $-1$ and enforces a twofold degeneracy. The same groups allow a weak ferromagnetic moment, along $b$ for $\Lv\perp b$ and perpendicular to $b$ for
$\Lv\parallel b$; the calculations give 0.14\,$\mu_B$ per Mn perpendicular to $b$ in MnBr$_4$, a canting of each Mn
moment by 1.6$^\circ$ from the antiparallel line, and at most 0.03\,$\mu_B$ per M along $b$ in the other compounds,
with cantings below 0.5$^\circ$.

The spin textures over the whole zone [Fig.~\ref{fig:texture}, top row] show how much of the altermagnetic texture
survives SOC. In MnBr$_4$ and FeBr$_4$ the spin of the top valence band stays mainly along $\Lv$ and keeps the $d$-wave
sign change between the two diagonals, with $2\langle S_L\rangle=\pm0.60$ (Mn) and $+0.54$, $-0.39$ (Fe) at
$(\frac14,\pm\frac14)$ and maxima of 0.89 and 0.78; the in-plane arrows follow the same pattern. Over the whole zone
this spin follows the sign of the exchange splitting without SOC, whose nodal lines are drawn dashed in
Fig.~\ref{fig:texture}, with correlations of 0.86 (Mn) and 0.85 (Fe),
against 0.15 (Co) and $-$0.22 (Ni), and SOC adds the components perpendicular to $\Lv$, which vanish without SOC. SOC also enlarges the
splitting on the diagonals, in MnBr$_4$ from 62\,meV to 104\,meV at $(\frac14,\pm\frac14)$ and 82\,meV at
$(-\frac14,\pm\frac14)$, the difference being the nonreciprocity along $a^*$. In CoBr$_4$ and NiBr$_4$ the spin
component along $\Lv$ is small on average (0.04 and 0.08) and smaller than the perpendicular components (0.14 and
0.21), so that their textures are set by SOC rather than by the exchange splitting; in NiBr$_4$ the texture is
moreover asymmetric in $k_2$, following the nonreciprocal shift of the bands along $b^*$. On the whole grid the
band energies obey Eqs.~(\ref{eq:Lperp}) and (\ref{eq:Lpar}) to within 0.1\,meV.

\subsection*{Enantiomers}
\begin{table}[b]
\caption{\label{tab:rs}\textbf{R against S enantiomer of the bromides.} Without SOC: largest splitting of the top valence band of S
on the path, $\Delta E^S_\mathrm{max}$, and largest deviation from $\Delta E_R(\mathbf k)=-\Delta E_S(\mathbf k)$ (meV).
With SOC ($\Lv$ on the easy axis of S, lines through $\Gamma$, top two valence bands): largest deviation of the R band
energies from the prediction of the section on enantiomers (meV) and correlation of the R spin component along $\Lv$ with
the predicted one, $-S_S(\mathbf k)$ for $\Lv\parallel a,b$ and $S_S(k_1,-k_2)$ for $\Lv\parallel c$.}
\centering\footnotesize\setlength{\tabcolsep}{4pt}
\begin{tabular}{lccccc}
\hline\hline
 & \multicolumn{2}{c}{no SOC} & \multicolumn{3}{c}{with SOC}\\
M & $\Delta E^S_\mathrm{max}$ & dev. & order & dev. & corr.\\
\hline
Mn & 62.5 & 0.02 & $F_xC_yF_z$ & 0.49 & $+$0.99\\
Fe & 15.1 & 0.75 & $C_xF_yC_z$ & 0.07 & $+$1.00\\
Co & 3.9 & 0.14 & $C_xF_yC_z$ & 1.29 & $+$0.99\\
Ni & 13.9 & 0.00 & $C_xF_yC_z$ & 0.01 & $+$1.00\\
\hline\hline
\end{tabular}

\end{table}

The R enantiomer is the mirror image of the S crystal. We generate it with the mirror $m_x:x\to-x$, which keeps the polar
$b$ axis. Without SOC the mirror maps the N\'eel state of S onto the N\'eel state of R with the same moment on
mirror-related sites, so that $E_{R,s}(k_1,k_2,k_3)=E_{S,s}(-k_1,k_2,k_3)$ for each spin $s$. In the plane $k_3=0$, which
contains all band paths and maps of this work, Eq.~(\ref{eq:dwave}) then gives
\begin{equation}
\Delta E_R(\mathbf k)=-\Delta E_S(\mathbf k):
\label{eq:RSnoSOC}
\end{equation}
for the same assignment of the moments to the two metal sites, the two enantiomers have opposite spin splittings at every
in-plane wave vector. The explicit calculations confirm this to within 0.02\,meV for Mn, whose top valence band splits by
62\,meV, and to within 0.75\,meV for all four metals [Table~\ref{tab:rs}; Supplementary Fig.~5].

The band structures of the two enantiomers show this directly (Supplementary Fig.~4). The moments are the same in
both: M1 carries spin up and its screw partner M2 spin down, with equal magnitudes (4.60\,$\mu_B$ for Mn). Nevertheless the
spin-up and spin-down bands exchange places on S$'$--$\Gamma$ and $\Gamma$--S, and the largest splitting of the top
valence band on $\Gamma$--S changes from $+62.5$\,meV in S to $-62.5$\,meV in R for Mn. Reversing the moments of one
enantiomer, a magnetic domain of the same energy, also reverses the splitting, so the sign of the splitting is set by the
product of the handedness and the N\'eel vector. Equations~(\ref{eq:screw}) and (\ref{eq:spinonly}) make $\Delta E$ odd in $k_2$ throughout the
zone, so a mirror image that also reverses the polarization ($m_y$) has the opposite splitting at every wave vector. For
$m_x$, which reverses the handedness alone, $\Delta E_R(k_1,k_2,k_3)=-\Delta E_S(k_1,k_2,-k_3)$, a full reversal only in the
planes $k_3=0$ and $\frac12$, consistent with the sign rules of ref.~\citenum{liang2026}. In the present
layered compounds the in-plane zone $k_3=0$ is the relevant one, and there the handedness alone reverses the splitting at
every wave vector.

With SOC the result depends on $\Lv$. Because $\Lv$ is an axial vector, $m_x$ keeps its component along $a$ and reverses
those along $b$ and $c$; with SOC the mirror image of the magnetic S crystal therefore carries reversed moments unless
$\Lv\parallel a$. For $\Lv\parallel a$ the mirror image of the S N\'eel state is the R N\'eel state with the same
$\Lv$, which gives $E_R(k_1,k_2)=E_S(-k_1,k_2)$ and $S_R(k_1,k_2)=S_S(-k_1,k_2)$ for the spin component along $\Lv$. For
$\Lv\parallel b$ or $c$ the mirror image carries $-\Lv$, and the R crystal with the same laboratory-frame $\Lv$ is its
time reverse, which gives
\begin{equation}
\begin{aligned}
E_R(k_1,k_2)&=E_S(k_1,-k_2),\\
(S_x,S_y,S_z)_R(k_1,k_2)&=(-S_x,S_y,S_z)_S(k_1,-k_2),
\end{aligned}
\label{eq:RS}
\end{equation}
with $x$, $y$, $z$ along $a$, $b$, $c$. Combined with the symmetries of each enantiomer, Eqs.~(\ref{eq:Lperp}) and (\ref{eq:Lpar}), this yields two distinct
outcomes. For $\Lv\parallel a$ and $\Lv\parallel b$ the band energies of the two enantiomers are identical, and the in-plane spin
components, which include the component along $\Lv$, are reversed while the out-of-plane component is kept,
$(S_x,S_y,S_z)_R(\mathbf k)=(-S_x,-S_y,S_z)_S(\mathbf k)$: combined with the screw of each enantiomer, $m_x$ acts as a
mirror through the layer plane. For $\Lv\parallel c$ no symmetry of a single enantiomer relates
$(k_1,k_2)$ to $(k_1,-k_2)$, so Eq.~(\ref{eq:RS}) reverses the band asymmetry itself: along the polar axis,
$E_R(k_2)-E_R(-k_2)=-[E_S(k_2)-E_S(-k_2)]$. The nonreciprocity along $b^*$ is then proportional to the product of the
handedness and $L_c$, a magnetochiral effect.

\begin{figure}[t]
\includegraphics[width=0.96\textwidth]{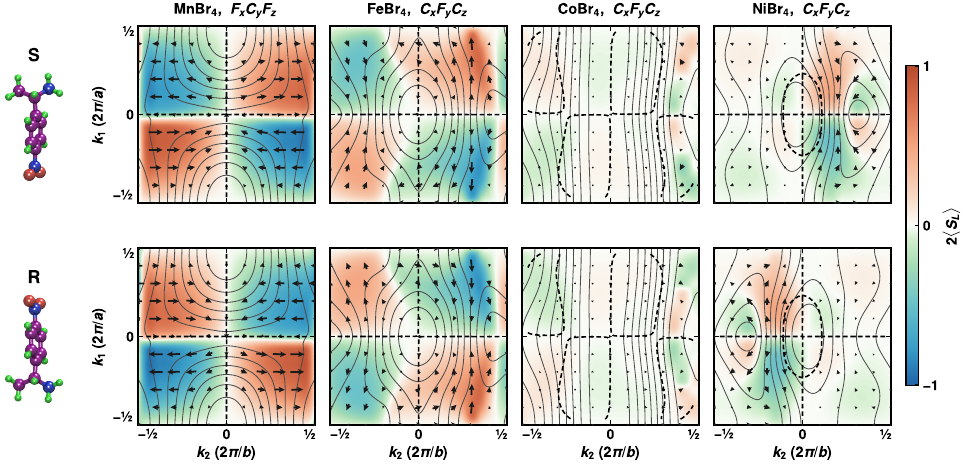}
\caption{\label{fig:texture}\textbf{Spin textures of the two enantiomers with SOC.} Top valence band of the
antiferromagnetic bromides over the in-plane Brillouin zone for the S (top) and R (bottom) enantiomers, with $\Lv$ on
the easy axis (column titles, Table~\ref{tab:soc}); left: the S and R cations. Color: spin component along $\Lv$,
$2\langle S_L\rangle$; arrows: in-plane spin $(2\langle S_b\rangle, 2\langle S_a\rangle)$, to scale; thin lines:
constant-energy contours; dashed lines: $\Delta E=0$ without SOC [Fig.~\ref{fig:maps}(b)].}
\end{figure}

The calculations of the R enantiomers confirm both outcomes [Figs.~\ref{fig:pm}(c) and \ref{fig:texture}, Table~\ref{tab:rs}]. For MnBr$_4$ ($\Lv\parallel b$): band energies equal to within 0.5\,meV, spin correlation with $-S_S$ of 0.99; FeBr$_4$ ($\Lv\parallel a$): band energies equal to within 0.1\,meV, spin correlation with $-S_S$ of 1.00; CoBr$_4$ ($\Lv\parallel a$): band energies equal to within 1.3\,meV, spin correlation with $-S_S$ of 0.99. For NiBr$_4$ ($\Lv\parallel c$) the R bands follow Eq.~(\ref{eq:RS}) to within 0.01\,meV, while at equal $\mathbf k$ they differ from the S bands by up to 34\,meV, and the asymmetry of the top valence band along $b^*$, up to 34\,meV, has opposite signs in the two enantiomers [Fig.~\ref{fig:pm}(c)].

The spin textures of both enantiomers over the whole zone extend this test from lines to the full in-plane
Brillouin zone (Fig.~\ref{fig:texture}; the three components are shown separately in Supplementary Fig.~10). For MnBr$_4$ and FeBr$_4$ the band energies of R and S agree to within 0.5 and 0.1\,meV at every
grid point, $S_x$ and $S_y$ are reversed and $S_z$ is unchanged, with correlations with this prediction of 0.996 or
better for all three components. For CoBr$_4$, whose spin component along $\Lv$ is small, the energies agree to within
1.4\,meV and the correlations are 0.85, 0.98 and 0.99 for the top and 0.96, 0.99 and 1.00 for the second valence band.
For NiBr$_4$ the R maps are the S maps reflected at $k_2=0$ with $S_x$ reversed, as required by Eq.~(\ref{eq:RS}), to
within 0.01\,meV and with correlations of 1.000, although the band energies at equal $\mathbf k$ differ by up to
34\,meV. The second valence
band and the bands and textures of each MnBr$_4$ enantiomer are shown in Supplementary Figs.~7--9.

\section*{Discussion}
\subsection*{Origin of the altermagnetic symmetry}
The altermagnetic symmetry of these compounds is supplied by the inorganic framework. A magnetic-symmetry analysis of the
undistorted tetragonal parent framework ($P4/mmm$) with the same in-layer N\'eel order gives a conventional
antiferromagnet, in which the two sublattices are related by a translation. Adding either the octahedral tilt or the
octahedral rotation of the parent lead bromide is sufficient to make the N\'eel state altermagnetic, and so is the
centrosymmetric combination of all tilts and rotations ($P2_1/c$, the symmetry of a racemate). Chirality and polarity are
therefore not needed for the spin splitting itself. They remove inversion and the mirrors, which matters once SOC is
included: they make the bands nonreciprocal, and they relate the two enantiomers by a mirror that reverses either the
in-plane spin texture or the nonreciprocity, depending on $\Lv$. Altermagnetism, chirality and polarity thus share one symmetry
element, the $2_1$ screw.

\subsection*{Chemical control}
The element analysis shows that the splitting is confined to the valence band, where M $3d$ and X $p$ states mix, while
the organic conduction band acts as a spectator. The organic cation is therefore a handle on the band alignment that does
not change the magnetic symmetry, and the halide is a handle on the size of the splitting through the M--X
hybridization. With SOC the band asymmetry is selected by the N\'eel vector relative to the polar axis, which offers a
route to control nonreciprocal transport through the magnetic anisotropy, for example through the choice of the metal.
Our MnCl$_4$ splitting, 31\,meV, is close to the 30\,meV predicted for a one-dimensional chiral manganese
chloride\cite{liang2026}, and replacing Cl by Br doubles it.

\subsection*{Experimental signatures and outlook}
The spin splitting is fixed by symmetry and offers clear experimental signatures. Spin-resolved photoemission, which
resolved altermagnetic splittings in MnTe and CrSb\cite{krempasky2024,reimers2024}, should find opposite spin polarization
on the diagonals $\Gamma$--S and $\Gamma$--S$'$, none along the axes, and the opposite pattern in the other enantiomer. The
weak ferromagnetic moment allowed by SOC makes an anomalous Hall response possible in hole-doped samples, as observed in the
altermagnet RuO$_2$\cite{feng2022}, and the $d$-wave splitting enables spin-polarized currents without a net
magnetization\cite{gonzalez2021}; the magneto-optical Kerr rotation is a further
probe\cite{smejkal2022landscape}. Chiral manganese(II) halides, including crystals in the space group $P2_1$, are already
synthesized\cite{li2025mncl,li2026mnhalide}, and layered manganese halide perovskites are well-known two-dimensional
antiferromagnets\cite{dejongh1974}, so direct synthesis is a natural route to the present compounds. As in these
materials, magnetic order sets in at low temperature, and a magnetic field can select the altermagnetic C stacking through
the weak ferromagnetic moment (the section on magnetic order).

\subsection*{Summary}
Derived from the chiral polar perovskite S-\cmpd{Pb}{Br}, the layered hybrid metal halides form a family of
chiral polar altermagnets. Although the small $3d$ ions do not keep the octahedral layer, the two metal sites of each layer remain
related by the $2_1$ screw, so every antiferromagnetic member has a $d$-wave spin splitting that vanishes on the in-plane
axes and on the zone boundary. The N\'eel state is the lowest of seven collinear orders for Mn, Fe, Co and Ni, with a
dominant antiferromagnetic coupling along the metal chains and negligible coupling between the layers, and Cu is
ferromagnetic. Each layer is therefore an altermagnet, and the C stacking, which keeps the bulk altermagnetic, can be
selected by a magnetic field through the weak ferromagnetic moment. The
splitting of the top valence band reaches 62\,meV in MnBr$_4$, twice the chloride value; it is carried by a Br $4p$ band with 24\% Mn $3d$ character,
is of exchange origin, and exceeds the splitting that SOC alone produces in the Mn $3d$ states by an order of magnitude.
Spin-orbit coupling adds a nonreciprocal band structure whose direction is fixed by the N\'eel vector relative to the polar
axis, and keeps the $d$-wave spin texture along the N\'eel vector in the Mn and Fe compounds. The handedness reverses the altermagnetic splitting at every in-plane wave vector without SOC and, with SOC, either the in-plane spin
texture or, for a N\'eel vector along $c$, the nonreciprocity itself. Chiral hybrid metal halides thus combine
altermagnetism with chirality and polarity in one chemically tunable structure.

\section*{Methods}
\subsection*{Structures}
Density-functional calculations were performed with VASP 5.4.4\cite{vasp1,vasp2}, projector-augmented-wave
potentials\cite{paw1,paw2} and the PBE functional\cite{pbe}. The $3d$ shell was treated with DFT$+U$ in the
rotationally invariant form\cite{dudarev1998}, with $U=3.9$, 5.3, 3.32 and 6.2\,eV for Mn, Fe, Co and Ni\cite{jain2011}
and 4.0\,eV for Cu. The structures were derived from S-\cmpd{Pb}{Br}\cite{afm2026}: Pb was replaced by M, and the cell
and all ions were relaxed with the D3(BJ) dispersion correction\cite{d3,d3bj} (520\,eV cutoff, residual forces below
0.01\,eV\,\AA$^{-1}$). The chlorides were obtained from the relaxed bromides by replacing Br by Cl and relaxing again.
All structures remain in $P2_1$, with two formula units (108 atoms) per cell.

\subsection*{Magnetic orders and bands}
Magnetic calculations used a 400\,eV cutoff, accurate precision, aspherical gradient corrections, a $\Gamma$-centered
$4\times4\times1$ mesh, no symmetry constraints and an energy tolerance of $10^{-6}$\,eV. The ferromagnetic (FM) and
in-layer N\'eel (antiferromagnetic, AFM) states were computed self-consistently, and the convergence of every run was
checked from the energy change of the last iterations. For FeCl$_4$ the first N\'eel calculation did not converge; it
was repeated from a converged ferromagnetic density with the moment of the second Fe reversed, so that both states have
the same $d^6$ orbital occupation. The other collinear orders were computed in $2\times1\times1$, $1\times2\times1$ and
$1\times1\times2$ supercells (216 atoms) with the same settings and $2\times4\times1$, $4\times2\times1$ and $4\times4\times1$
meshes, and each was compared with the N\'eel order computed in the same supercell; the supercell and unit-cell N\'eel
energies differ by a nearly constant 0.7--0.9\,meV per M. Supercell runs that converged to a different DFT$+U$ orbital
state from the default start, mainly those of the $d^6$ Fe compounds, were repeated from the converged unit-cell N\'eel
density repeated over the supercell, with the magnetization reversed on the flipped sites. Every run was checked to keep
its sign pattern, with moments of equal magnitude on all metal sites. Bands were computed non-self-consistently along
X--$\Gamma$--Y--S$'$--$\Gamma$--S--X, with X $=(\frac12,0)$, Y $=(0,\frac12)$, S $=(\frac12,\frac12)$ and S$'=(-\frac12,\frac12)$ in
units of the reciprocal lattice vectors, on a $13\times13$ grid covering the in-plane Brillouin zone and, for MnBr$_4$,
on a $21\times21$ grid of one quadrant. Element characters were obtained from the projections of the Kohn-Sham states on
the atomic spheres, summed over the metal, the halide and the molecular atoms (C, N, O, H of the cations, the nitro
groups and the water) and normalized over these three groups. The orbital weights of Fig.~\ref{fig:elements}(b) are
averaged over the two spin channels. The constant-energy maps of Fig.~\ref{fig:maps}(a) show the valence-band intensity,
broadened by a Gaussian of 6\,meV and given by the brightness, with the bands interpolated from the $21\times21$ grid
unfolded with Eqs.~(\ref{eq:screw}) and (\ref{eq:spinonly}). The splitting maps of Fig.~\ref{fig:maps}(b,c) use the
$13\times13$ grid with bicubic interpolation, and the DOS of Fig.~\ref{fig:structure}(c) uses the same grid with a
Gaussian width of 15\,meV. The largest splitting of VB1 of MnBr$_4$, 62.5\,meV, lies at
$\mathbf k=(\mp0.237,0.237)$.

\subsection*{Spin-orbit coupling, spin textures and enantiomers}
SOC was included in the non-collinear formulation\cite{hobbs2000}. The magnetic anisotropy was obtained from
self-consistent energies with the N\'eel vector $\Lv$ along $a$, $b$ and $c$ (tolerance $10^{-8}$\,eV)\cite{vaspsoc}, and
the band asymmetry from non-self-consistent bands on lines $-\mathbf k\ldots\mathbf k$ through $\Gamma$ along $a^*$, the
diagonal and $b^*$, with $\Lv$ on the easy axis, and on a $20\times20$ grid covering the in-plane Brillouin zone
($k_1,k_2=-\frac12+n/20$, $k_3=0$) for both enantiomers. Spin expectation values $2\langle\mathbf S\rangle/\hbar$ were taken from
the projections on the atomic spheres, and the canting of the moments from the moment vectors on the two metal spheres in
the self-consistent calculations with $\Lv$ on the easy axis, in which the moments were not constrained. To separate SOC from exchange, the Mn compound was also computed without spin
polarization and then with SOC and zero initial moments; this non-magnetic reference lies 5.0\,eV per Mn above the
N\'eel state and has two self-consistent solutions, 0.13\,eV per cell apart, of which the lower one is used. The same
calculation was done for the non-magnetic Pb parent. The R enantiomers were generated as exact mirror images
$m_x:x\to-x$ of the relaxed S structures, which keeps the polar axis $b$, and computed with the same initial moments on
mirror-related sites. Space groups and magnetic space groups were
determined with spglib\cite{spglib2024}.

\subsection*{Polarization}
The polarization was computed with the Berry-phase method\cite{kingsmith1993,resta1994} as the sum of the ionic and
electronic contributions along $b$ (VASP 6.6.1 on GPUs), for the relaxed structures in the N\'eel state with the
settings of the magnetic calculations ($4\times4\times1$ mesh, 400\,eV cutoff, the same $U$, energy tolerance
$10^{-7}$\,eV). The R structures of this calculation are the mirror images $m_y:y\to-y$ of the relaxed S structures,
which reverse $b$; they are the R structures of the band calculations rotated by $180^\circ$ about $c$. Because $P_b$
is defined only modulo the quantum $eb/\Omega$ (10.5--11.1\,$\mu$C\,cm$^{-2}$), it was followed continuously along a
path from a non-polar reference, computed with the same settings: the roto-displacive path of the Pb parent from its
non-polar $P2_12_12$ reference ($P=0$ by symmetry) in steps of $\frac18$, with Pb replaced by M and Br by X, followed by a
linear interpolation in three steps to the relaxed S crystal. Each image takes the value closest to that of the previous
one; the largest change between neighboring images is 4.2\,$\mu$C\,cm$^{-2}$, below half a quantum for every compound.
The values closest to zero differ from the continuous ones by one quantum for M = Mn--Ni and coincide for Cu.

\section*{Data availability}
The data that support the findings of this article are available from the authors upon reasonable request.

\section*{Code availability}
The scripts used to set up and analyse the calculations are available from the corresponding authors upon reasonable request.

\bibliographystyle{naturemag}
\bibliography{references}

\section*{Acknowledgments}
P.G. and J.F. acknowledge Olle Engkvists Stiftelse for financial support.
P.G. acknowledges financial support from the strength area \emph{AI for research} at Uppsala University.
B.S. acknowledges financial support from Swedish Research Council (grant no.~2022-04309), STINT Mobility Grant for
Internationalization (grant no.~MG2022-9386) and Carl Tryggers Stiftelse (grant no.~25:4513).
Computational resources were provided by the National Academic Infrastructure for Supercomputing in Sweden (NAISS),
funded by the Swedish Research Council.
The calculations were performed under projects NAISS 2025/22-1414, UPPMAX 2026/1-32 and NAISS 2026/1-46.

\section*{Author contributions}
P.G. conceived the project, performed the calculations and the analysis, and wrote the manuscript. B.S. and J.F. supervised the work. All authors discussed the results and revised the manuscript.

\section*{Competing interests}
The authors declare no competing interests.

\end{document}


\title{Supplementary Information for ``Chiral polar $d$-wave altermagnets with magnetochiral spin splitting in
two-dimensional hybrid metal halides''}

\author{Palanichamy Gayathri}
\author{Biplab Sanyal}
\author{Jonas Fransson}
\affiliation{Department of Physics and Astronomy, Uppsala University, Box-516, 75237, Uppsala, Sweden}

\maketitle

\section*{Collinear orders compared in supercells}
Supplementary Fig.~\ref{fig:orders} shows the collinear orders whose energies are listed in Supplementary Table~\ref{tab:order} and shown in Fig.~2(b) of the main text. The supercells,
$k$-point meshes and checks are described in the Methods of the main text. Each order was computed for all ten compounds
S-\cmpd{M}{X} (M = Mn, Fe, Co, Ni, Cu; X = Br, Cl); the figure uses the metal positions of the relaxed MnBr$_4$ cell.

\begin{table}[h]
\caption{\label{tab:order}\textbf{Energies of the collinear magnetic orders.} Energies of the orders of Supplementary Fig.~1 relative to
the in-layer N\'eel order (C-type in the notation of Wollan and Koehler, ref.~25 of the main text) computed in the same supercell (meV per M;
positive: N\'eel lower). A and G differ from FM and C only in the stacking of the layers and are given relative to them
(A$-$FM, G$-$C): both are below 0.01\,meV per M ($<$0.01) in every compound except A in FeCl$_4$ ($+$0.09), because the
layers are decoupled. FM, A, C, G and E follow the same notation; E is the
$\uparrow\uparrow\downarrow\downarrow$ order along the chains. FM, stripe-1 and stripe-2: $2\times1\times1$ cell; E:
$1\times2\times1$; A and G: $1\times1\times2$.}
\centering\footnotesize\setlength{\tabcolsep}{4pt}
\begin{tabular}{llccccccc}
\hline\hline
M & X & FM & A$-$FM & C & G$-$C & E & stripe-1 & stripe-2\\
\hline
Mn & Br & $+$7.13 & $<$0.01 & 0 & $<$0.01 & $+$3.48 & $+$0.88 & $+$6.20\\
Fe & Br & $+$2.65 & $<$0.01 & 0 & $<$0.01 & $+$1.32 & $+$0.78 & $+$1.86\\
Co & Br & $+$1.56 & $<$0.01 & 0 & $<$0.01 & $+$0.78 & $+$0.43 & $+$1.12\\
Ni & Br & $+$3.78 & $<$0.01 & 0 & $<$0.01 & $+$1.89 & $+$1.27 & $+$2.48\\
Cu & Br & $-$1.73 & $<$0.01 & 0 & $<$0.01 & $-$0.87 & $-$0.82 & $-$0.92\\
\hline
Mn & Cl & $+$7.64 & $<$0.01 & 0 & $<$0.01 & $+$3.75 & $+$0.45 & $+$7.17\\
Fe & Cl & $+$1.74 & $+$0.09 & 0 & $<$0.01 & $+$0.87 & $+$0.38 & $+$1.36\\
Co & Cl & $+$0.68 & $<$0.01 & 0 & $<$0.01 & $+$0.34 & $+$0.16 & $+$0.52\\
Ni & Cl & $+$2.02 & $<$0.01 & 0 & $<$0.01 & $+$1.01 & $+$0.55 & $+$1.46\\
Cu & Cl & $-$0.90 & $<$0.01 & 0 & $<$0.01 & $-$0.44 & $-$0.50 & $-$0.40\\
\hline\hline
\end{tabular}

\end{table}

\begin{figure}[h]
\includegraphics[width=\textwidth]{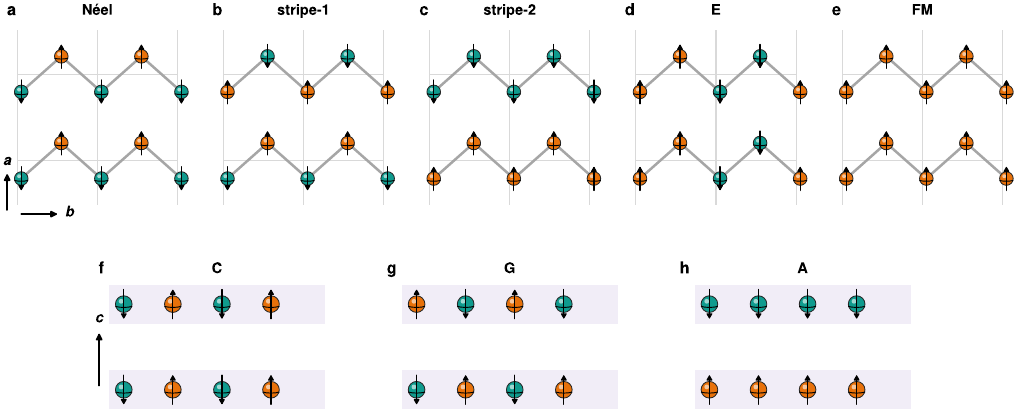}
\caption{\label{fig:orders}Collinear orders compared in supercells, drawn on the metal positions of S-\cmpd{Mn}{Br}
(spins drawn as spin tops; orange: up, teal: down). (a--e) One layer seen along $c$, two cells along $a$ and $b$; gray lines: nearest
metal pairs, which form zigzag chains along $b$. (a) N\'eel order of the unit cell, (b, c) stripe orders and (e) FM in
the $2\times1\times1$ cell, (d) E order ($\uparrow\uparrow\downarrow\downarrow$ along the chains, E-type) in the $1\times2\times1$ cell. (f--h) Two layers seen along $a$ (shaded:
inorganic layers; layer spacing not to scale) in the $1\times1\times2$ cell: (f) C, the N\'eel order repeated in every
layer, (g) G, the N\'eel order reversed in the next layer, and (h) A, ferromagnetic layers with alternating moments.}
\end{figure}

\section*{Magnetic energies and splittings of all compounds}
\begin{figure}[h]
\includegraphics[width=\textwidth]{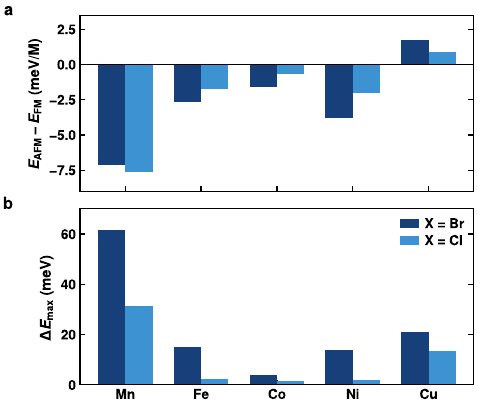}
\caption{\label{figS:trends}(a) Energy of the N\'eel state relative to the ferromagnet and (b) largest spin splitting
$\Delta E_\mathrm{max}$ of the top valence band over the in-plane zone, for the bromides (dark blue) and chlorides (light blue).}
\end{figure}

Supplementary Fig.~\ref{figS:trends} shows the energy of the N\'eel state relative to the ferromagnet and the largest
spin splitting of the top valence band for all ten compounds; the values are listed in Table~1 of the main text.

\section*{Valence bands of all compounds}
\begin{figure}[h]
\includegraphics[width=\textwidth]{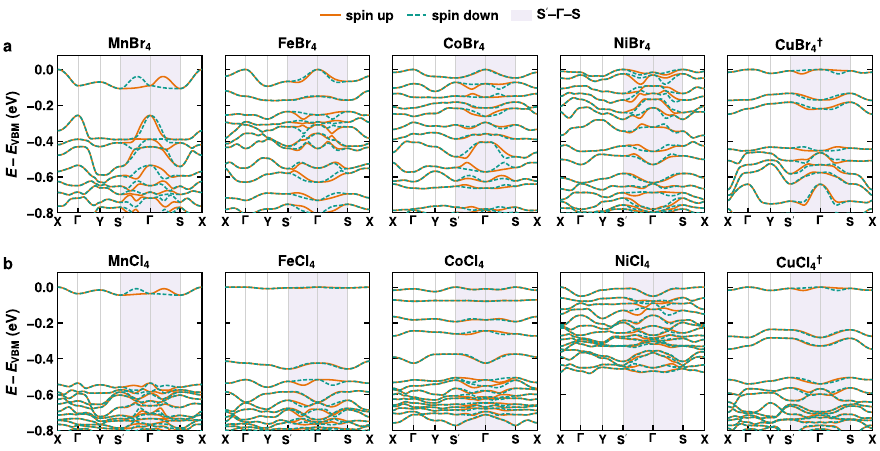}
\caption{\label{figS:bandsall}Valence bands of the N\'eel state without SOC for (a) the bromides and (b) the chlorides,
relative to the VBM. Spin up: orange, solid; spin down: teal, dashed; shaded: S$'$--$\Gamma$--S. $^\dagger$Ferromagnetic state lower in
energy than the N\'eel state (Cu).}
\end{figure}

Supplementary Fig.~\ref{figS:bandsall} shows the valence bands of the N\'eel state without SOC for all compounds; the
corresponding splitting maps are in Fig.~3 of the main text.

\section*{Bands of the two enantiomers}
\begin{figure}[h]
\includegraphics[width=\textwidth]{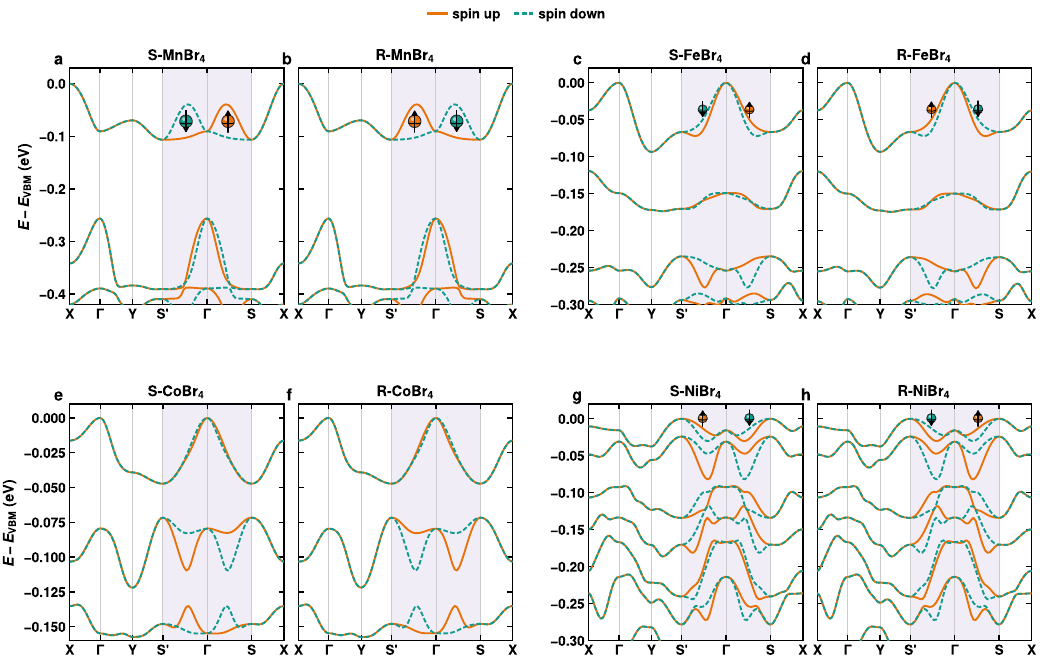}
\caption{\label{figS:rsbands}Top valence bands of the S and R enantiomers in the N\'eel state without SOC, relative to the
VBM: (a, b) MnBr$_4$, (c, d) FeBr$_4$, (e, f) CoBr$_4$ and (g, h) NiBr$_4$. In both enantiomers M1 carries spin up and
M2 spin down. Spin up: orange, solid; spin down: teal, dashed; shaded: S$'$--$\Gamma$--S. The spin tops mark the largest splitting on S$'$--$\Gamma$ and $\Gamma$--S and give the spin of the higher
band (inside the hump for MnBr$_4$, on top of it for the smaller splittings of FeBr$_4$ and NiBr$_4$); they are
reversed between S and R.}
\end{figure}

Supplementary Fig.~\ref{figS:rsbands} shows the top valence bands of both enantiomers without SOC; the splittings of the top
valence band on the path are compared in Supplementary Fig.~\ref{figS:rspaths}; they are opposite at every wave vector to within
0.75\,meV (Table~3 of the main text).

\begin{figure}[h]
\includegraphics[width=\textwidth]{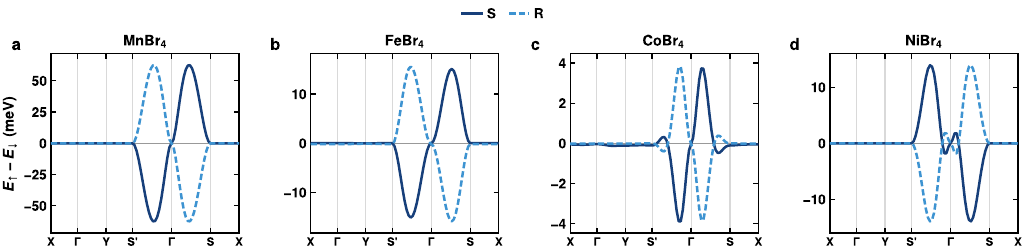}
\caption{\label{figS:rspaths}S (dark blue, solid) against R (light blue, dashed) enantiomer, N\'eel state without SOC:
$E_\uparrow-E_\downarrow$ of the top valence band on the path for (a) MnBr$_4$, (b) FeBr$_4$, (c) CoBr$_4$ and
(d) NiBr$_4$.}
\end{figure}

\section*{Magnetic anisotropy and band asymmetry}
\begin{figure}[h]
\includegraphics[width=0.62\textwidth]{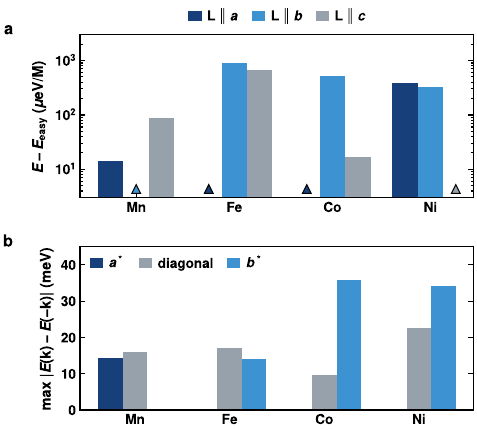}
\caption{\label{figS:mae}(a) Magnetic anisotropy of the bromides: energy of $\Lv$ along $a$, $b$, $c$ relative to the
easy axis on a logarithmic scale; triangles mark the easy axis. (b) Largest band asymmetry $|E(\mathbf k)-E(-\mathbf k)|$
of the top two valence bands along $a^*$, the diagonal and $b^*$, with $\Lv$ on the easy axis; missing bars are below
0.1\,meV.}
\end{figure}

Supplementary Fig.~\ref{figS:mae} shows the magnetic anisotropy and the largest band asymmetry of the bromides listed in
Table~2 of the main text.

\section*{Spin textures with spin-orbit coupling}
\begin{figure}[h]
\includegraphics[width=\textwidth]{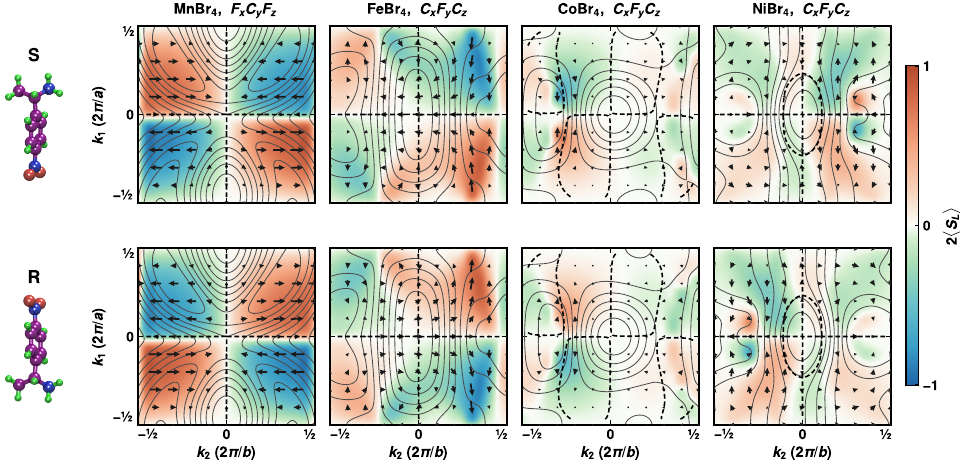}
\caption{\label{fig:texturevb2}As Fig.~6 of the main text, for the second valence band.}
\end{figure}

\begin{figure}[h]
\includegraphics[width=\textwidth]{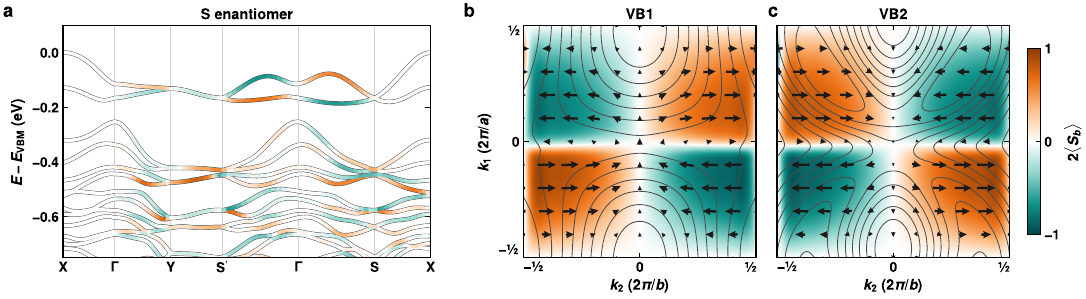}
\caption{\label{fig:mnS}S-\cmpd{Mn}{Br}, N\'eel state with SOC and $\Lv\parallel b$. (a) Bands on
X--$\Gamma$--Y--S$'$--$\Gamma$--S--X colored by $2\langle S_b\rangle$. (b, c) Spin textures of the top (VB1) and second
(VB2) valence band over the in-plane zone; color $2\langle S_b\rangle$, arrows in-plane spin, gray lines constant-energy
contours.}
\end{figure}

\begin{figure}[h]
\includegraphics[width=\textwidth]{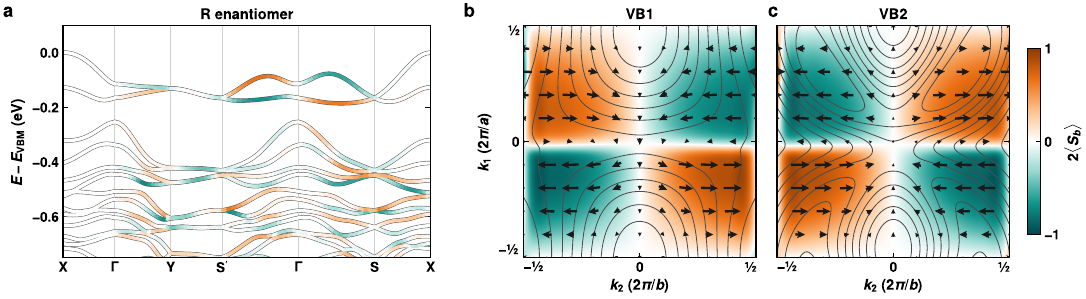}
\caption{\label{fig:mnR}As Supplementary Fig.~\ref{fig:mnS}, for R-\cmpd{Mn}{Br} with the same $\Lv$.}
\end{figure}

\begin{figure}[h]
\includegraphics[width=\textwidth]{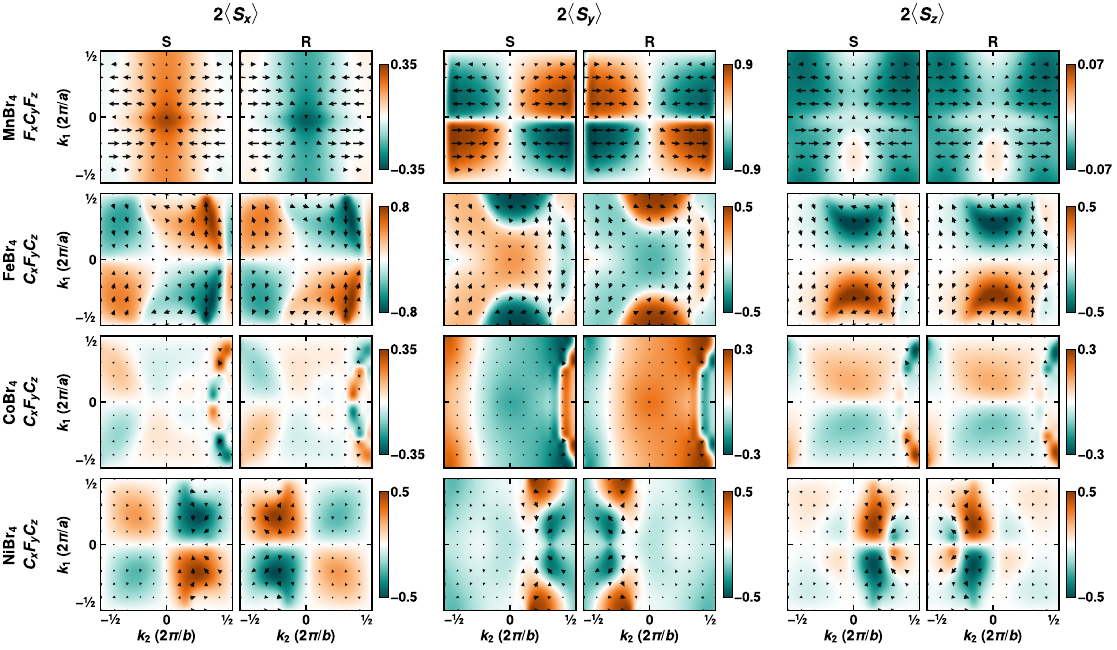}
\caption{\label{fig:components}Spin components $2\langle S_x\rangle$, $2\langle S_y\rangle$ and $2\langle S_z\rangle$
($x$, $y$, $z$ along $a$, $b$, $c$) of the top valence band with SOC over the in-plane zone, for the S and R enantiomers
of the bromides with $\Lv$ on the easy axis (rows; ground state in Bertaut's notation). Each S, R pair shares one color
scale. Arrows: in-plane spin $(2\langle S_y\rangle, 2\langle S_x\rangle)$ to scale, the same in all panels. $k_1$ and $k_2$ as in Fig.~6 of the main text.}
\end{figure}

Supplementary Fig.~\ref{fig:texturevb2} shows the second valence band on the same grid as Fig.~6 of the main text; its spin
component along $\Lv$ is opposite to that of the top valence band wherever the two form the altermagnetic pair.
Figures~\ref{fig:mnS} and \ref{fig:mnR} show, for each MnBr$_4$ enantiomer, the bands with SOC on the path of the main
text together with the textures of the top two valence bands. The band energies of the two enantiomers are equal to
within 0.5\,meV and all colors are reversed. Supplementary Fig.~\ref{fig:components} shows the three spin components separately
for both enantiomers of all four bromides. For MnBr$_4$, FeBr$_4$ and CoBr$_4$ ($\Lv\parallel b$ or $a$) the in-plane
components $S_x$ and $S_y$ of R are the reverse of those of S at every $\mathbf k$ and $S_z$ is unchanged; for NiBr$_4$
($\Lv\parallel c$) the R maps are the S maps reflected at $k_2=0$, with $S_x$ reversed and $S_y$, $S_z$ unchanged
[Eq.~(7) of the main text].

\section*{Exchange against spin-orbit splitting}
\begin{figure}[h]
\includegraphics[width=\textwidth]{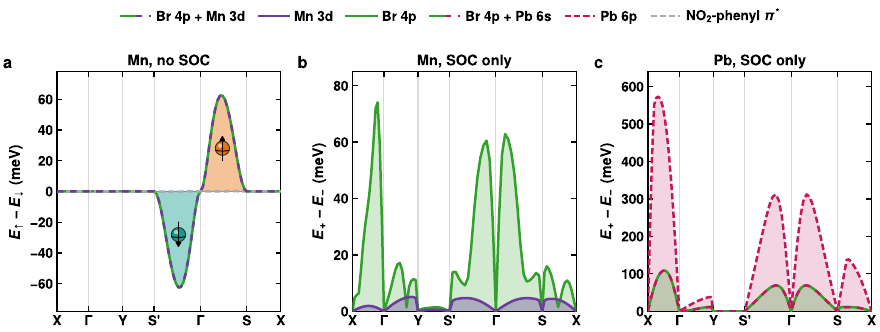}
\caption{\label{figS:socvsexch}Spin splitting along the band path without and with SOC,
each curve colored by the element character of its band. (a) MnBr$_4$, N\'eel state without SOC: $E_\up-E_\dn$ of the top valence band (Br $4p$ + Mn
$3d$) and of the lowest conduction band (nitrophenyl $\pi^*$). (b) MnBr$_4$ without magnetism, with SOC: splitting
$E_+-E_-$ of the Kramers pair at the Fermi level (Mn $3d$) and of the most strongly split Br $4p$ pair, 1.76\,eV below the
Fermi level. (c) Pb parent, non-magnetic with SOC: the Pb $6p$ conduction pair and the top valence pair (Br $4p$ + Pb
$6s$). Two-tone lines mark bands with two components above 20\%; solid: valence, dashed: conduction. In (a) the area is
orange where the spin-up band is higher and teal where the spin-down band is higher; the spin tops give the spin of the
higher band.}
\end{figure}

Supplementary Fig.~\ref{figS:socvsexch} compares the exchange splitting of the N\'eel state without SOC with the splitting
that SOC alone produces in the non-magnetic compounds, as discussed in the main text.

\section*{Density of states}
\begin{figure}[h]
\includegraphics[width=\textwidth]{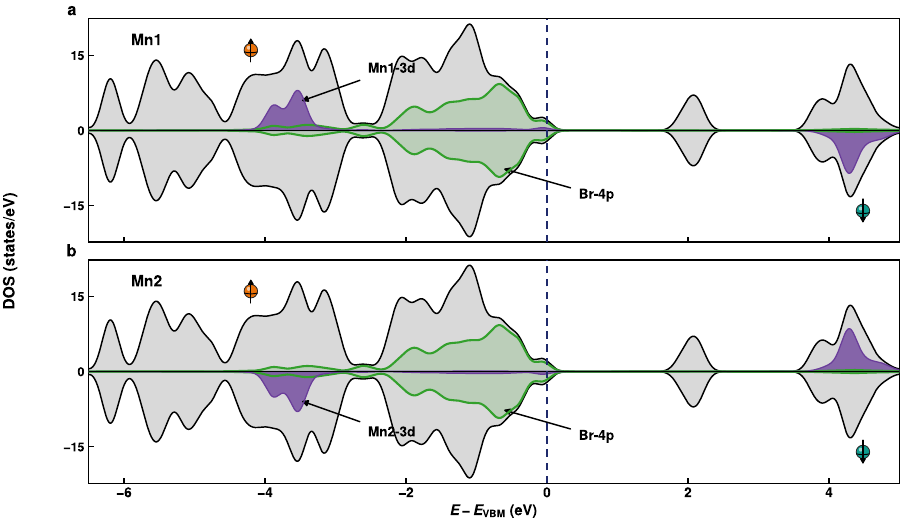}
\caption{\label{figS:dos}DOS of S-\cmpd{Mn}{Br} in the N\'eel state without SOC over the whole Brillouin zone,
relative to the VBM (spin up positive, spin down negative; $6\times6\times1$ grid, Gaussian width 0.1\,eV): total
(gray), $3d$ of (a) Mn1 and (b) Mn2 (purple) and Br $4p$ (green). The occupied $3d$ states are spin up on Mn1 and spin
down on Mn2 (high-spin $d^5$), 3.5--4\,eV below the VBM, and the empty ones about 4.3\,eV above it. The total DOS is the
same for both spins, so the altermagnetic splitting does not show in it; it appears in the DOS of one half of the zone
[Fig.~1(c) of the main text].}
\end{figure}

Supplementary Fig.~\ref{figS:dos} gives the site-projected DOS of S-\cmpd{Mn}{Br} over the whole Brillouin zone.

